 \documentclass[final,5p,times,twocolumn,number,]{elsarticle}
\biboptions{sort&compress}

\usepackage{amssymb}
\usepackage{lipsum}
\usepackage{amsmath}
\usepackage{comment}

\journal{Nuclear Instruments and Methods in Physics Research A}

\begin{document}

\begin{frontmatter}



\title{ A new Oslo method
normalization procedure using a Bayesian inference framework}


\author[first,second]{A. Sebastian}

\author[first]{P. Giuliani}
\author[first]{A. Spyrou}
\author[third]{D. L. Bleuel}
\author[ninth]{J. A. Clark}
\author[first,second,fourth]{C. Dembski}
\author[tenth]{P. DeYoung}
\author[first]{E. C. Good}
\author[fifth,sixth]{T. H. Ogunbeku}
\author[first,third,seventh]{A. L. Richard}
\author[ninth]{D. Santiago-Gonzalez}
\author[ninth]{G. Savard}
\author[first]{M.K. Smith}
\author[third]{A. Sweet}
\author[first,second,eighth]{A. Tsantiri}

\affiliation[first]{%
    organization={Facility for Rare Isotope Beams, Michigan State University},
    addressline={640 South Shaw Lane},
    city={East Lansing},
    postcode={48824},
    state={MI},
    country={USA}
}

\affiliation[second]{Department of Physics and Astronomy, Michigan State University, East Lansing, Michigan 48824, USA}

\affiliation[third]{Lawrence Livermore National Laboratory, 7000 East Ave, Livermore, CA 94550, USA }

\affiliation[fourth]{University of Notre Dame, Holy Cross Dr, Notre Dame, IN 46556, USA}

\affiliation[fifth]{Department of Physics and Astronomy, Mississippi State University, Mississippi State, Mississippi 39762, USA}
\affiliation[sixth]{Department of Radiation Oncology, Virginia Commonwealth University, Richmond, Virginia, 23284, USA }

\affiliation[seventh]{Department of Physics and Astronomy, Ohio University, Athens, OH 45701 USA }

\affiliation[eighth]{ University of Regina, 3737 Wascana Pkwy, Regina, SK S4S 0A2, Canada}

\affiliation[ninth]{
    Argonne National Laboratory,
    Lemont, Illinois 60439, USA
}

\affiliation[tenth]{
    Department of Physics,
    Hope College,
    Holland, Michigan 49423, USA
}

\begin{abstract}

Nuclear level densities (NLDs) and $\gamma$-ray strength functions
($\gamma$SFs) are essential inputs to statistical nuclear reaction
models used to calculate neutron-capture cross sections and
astrophysical reaction rates. The Oslo method provides an
experimental approach for extracting these quantities. However,
their absolute normalization relies on external experimental or
theoretical constraints, introducing systematic uncertainties in
addition to the statistical uncertainties associated with the
extraction procedure. In this work, we present a Bayesian framework
to quantify both sources of uncertainty using model parameters of
the NLD and $\gamma$SF models implemented in TALYS 2.0. The resulting
posterior distributions are propagated to calculate the
$^{99}\mathrm{Zr}(n,\gamma)^{100}\mathrm{Zr}$ neutron-capture cross
section and astrophysical reaction rate.

\end{abstract}




\end{frontmatter}




\section{Introduction}

Neutron-capture reactions play a central role in both nuclear astrophysics and
nuclear technology~\cite{Denissenkov2018,Haight2015}. In astrophysical environments, neutron-induced reactions
govern the synthesis of heavy elements through the slow ($s$), intermediate
($i$), and rapid ($r$) neutron-capture processes, thereby shaping the elemental
abundances observed throughout the universe~\cite{sprocess,Siegel2019,Cowan2019,Choplin2021iProcess}. Accurate neutron-capture cross
sections are also essential for numerous technological applications, including
reactor design, nuclear waste transmutation, and stockpile stewardship~\cite{Haight2015}. For
many nuclei of interest, particularly those far from the valley of stability,
direct neutron-capture measurements are experimentally infeasible because of
the short half-lives of the target nuclei and the limited production rates of
radioactive beams. Consequently, indirect experimental techniques have become
indispensable for constraining the nuclear properties required to calculate
neutron-capture cross sections~\cite{Larsen2019, Wiedeking2025}.

Neutron-capture cross sections are commonly calculated within the Hauser–Feshbach statistical framework ~\cite{Hauser1952}, which relies on nuclear properties such as the nuclear level density (NLD) and the $\gamma$-ray strength function ($\gamma$SF) to describe the formation and decay of the compound nucleus. A variety of
indirect experimental techniques have been developed to constrain these
quantities. Measurements such as particle evaporation spectra and neutron
resonance analyses provide information on the NLD, while photonuclear
reactions and nuclear resonance fluorescence are commonly used to investigate
the $\gamma$SF~\cite{Voinov2019,Angell2010,Mughabghab2018,Kawano2020}. Among these approaches, the Oslo method~\cite{guttormsen1987,schiller2000} and its extension,
the $\beta$-Oslo method~\cite{spyrou2014}, are unique in their ability to simultaneously extract
both the NLD and the $\gamma$SF from a single experimental dataset. In this
work, we focus on the $\beta$-Oslo method, which extends Oslo-type analyses to
$\beta$-decay populated nuclei that are inaccessible to conventional
reaction-based measurements.

The extraction of the NLD and $\gamma$SF with the $\beta$-Oslo method is
fundamentally an inverse problem~\cite{schiller2000}. While the analysis determines the functional dependence of both quantities, their normalization, i.e., the overall scaling and slope correction, requires additional constraints. Conventionally, the NLD is normalized using known discrete levels at low excitation energies and the level density at the neutron separation energy inferred from neutron resonance spacings ($D_0$). The $\gamma$SF normalization is constrained using the average total radiative width ($\langle \Gamma_\gamma \rangle$) at the neutron separation energy. The resulting NLD and $\gamma$SF inherit uncertainties from the Oslo method itself and the normalization constraints ~\cite{guttormsen1987}. This  NLD and $\gamma$SF are subsequently used to constrain theoretical nuclear models ~\cite{talys} , which provide the inputs required to calculate neutron-capture cross sections and astrophysical reaction rates. However, this procedure becomes particularly challenging for nuclei far from stability, where experimental normalization constraints such as $D_0$ and $\langle \Gamma_\gamma \rangle$ are often unavailable. In such cases, the normalization must rely on theoretical model predictions or systematic trends, introducing additional sources of uncertainty that are difficult to quantify in a statistically consistent manner.

\begin{figure*}[t]
  \centering
  \begin{minipage}[b]{0.33\textwidth}
    \centering
    \includegraphics[width=0.95\textwidth, height = 5cm]{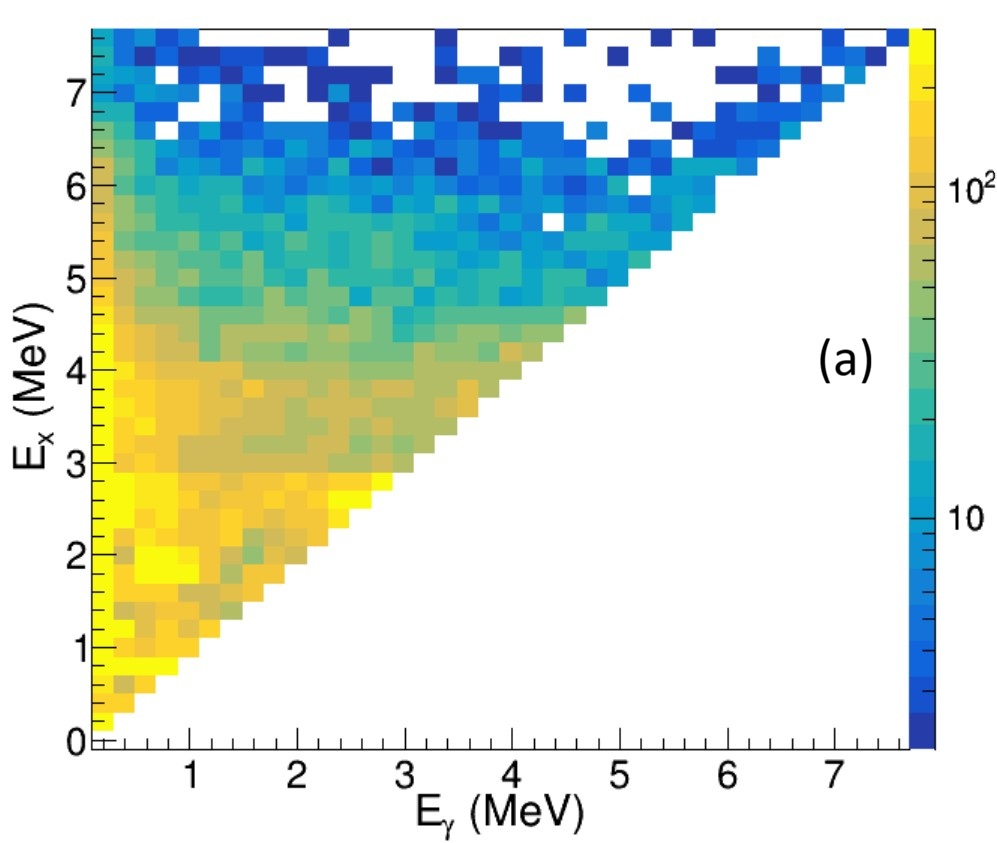}
  \end{minipage}
  \hspace{-0.75em}
  \begin{minipage}[b]{0.33\textwidth}
    \centering
    \includegraphics[width=1.0\textwidth, height = 5 cm]{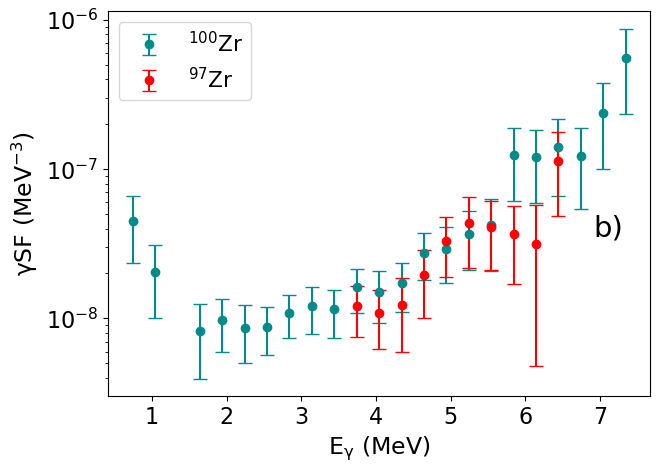}
  \end{minipage}
  \hspace{-0.75em}
  \begin{minipage}[b]{0.33\textwidth}
    \centering
    \includegraphics[width=0.9\textwidth, height = 5cm]{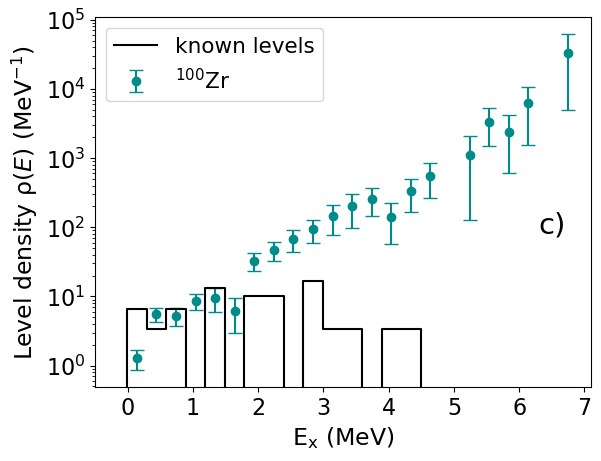}
  \end{minipage}
  \caption{a) Raw matrix populated in the $\beta$ decay of $^{100}$Y. 
(b) The cyan points with error bars correspond to the unnormalized $\gamma$SF of $^{100}$Zr~\cite{sebastian100Zr} Also shown are the experimental $\gamma$SF data for $^{97}$Zr (red points)~\cite{Sebastian2026_97Zr} 
(c) The cyan points with error bars correspond to the unnormalized NLD of $^{100}$Zr~\cite{sebastian100Zr}. 
}
  \label{fig:2dmattrix}
\end{figure*}

Furthermore, the complete set of parameters, including normalization parameters and theoretical model
parameters, may exhibit strong correlations. Different combinations of these
parameters can provide similarly acceptable descriptions of the available
experimental constraints, resulting in extended regions of parameter space with
comparable likelihood. Conventional analyses typically determine a single best-fit solution by minimizing the sum of the residual squares defined in a $\chi^2$ function (or equivalently maximizing the likelihood) and
estimate uncertainties from local confidence regions around the optimum
solution~\cite{Wiedeking2021,Pathirana2026}. While this approach is effective when the likelihood surface is well
approximated by a Gaussian distribution, and when the model bias is comparably small, it may not fully characterize the
uncertainty when the parameter space contains strong correlations or multiple
physically plausible solutions~\cite{gelman2013bayesian}. In particular, local uncertainty estimates may
fail to capture multiple separated regions of parameter space with comparable
statistical support or accurately represent the full range of possible
parameter combinations consistent with the available information. Finally, if the underlying model is biased and fails to reproduce some trends in the data, a $\chi^2$-minimization approach could report uncertainty estimates that fail to account for that discrepancy.

Bayesian inference~\cite{gelman2013bayesian,phillips2021get} provides a natural framework for addressing these challenges.
Experimental information and prior physical knowledge
are combined through Bayes' theorem to obtain a posterior probability
distribution describing all parameter combinations consistent with the
available constraints. Sampling this posterior, in many cases through Markov Chain Monte Carlo
(MCMC) methods~\cite{gilks1995markov,hastings1970monte}, enables the uncertainties and correlations among the
 parameters to be quantified and propagated in a statistically consistent manner.

In this work, we present a Bayesian framework to constrain the parameters of theoretical NLD and $\gamma$SF models using the experimental data, incorporating the normalization procedure directly into the inference. The proposed method expands on the approach showcased in \cite{Sebastian2026_97Zr}, and it allows both the statistical and systematic uncertainties to be quantified by these models parameters. The resulting posterior distributions provide Bayesian credible intervals for
the NLD and $\gamma$SF while accounting for parameter correlations and
uncertainty propagation. The methodology is demonstrated using
$\beta$-Oslo data, and its impact on calculated neutron-capture cross sections
and astrophysical reaction rates is investigated. More broadly, the increased adoption of Bayesian frameworks can provide improved constraints on nuclear inputs relevant to astrophysical processes and, consequently, help reduce uncertainties in predicted nucleosynthesis abundance patterns.

\section{The normalization and uncertainty quantification in the Oslo method}

The methodology presented in this work is generally applicable to the normalization and uncertainty quantification of any Oslo-method analysis. In this article, we demonstrate the approach using the NLD and $\gamma$SF of $^{100}$Zr extracted from the $\beta$ decay of $^{100}$Y through the $\beta$-Oslo method~\cite{sebastian100Zr}. Since the $\beta$-Oslo method has been extensively described in the literature ~\cite{Larsen2019,spyrou2024,spyrou2024_60Fe,Liddik2016}, we only provide a brief overview here for completeness.

The analysis begins by measuring the $\gamma$-ray energy ($E_{\gamma}$) and excitation energy ($E_x$) following the $\beta$ decay of $^{100}$Y using the Summing NaI detector~\cite{simon2013}. These data are used to construct the raw two-dimensional $(E_{\gamma},E_x)$ coincidence matrix representing the population of excited states in $^{100}$Zr as shown in Fig.\ref{fig:2dmattrix}(a). The raw matrix is unfolded using the detector response~\cite{guttormsen1996} and subsequently subjected to the primary $\gamma$-ray extraction procedure~\cite{guttormsen1987} to obtain the primary $\gamma$-ray matrix, $F(E_x,E_\gamma)$ \footnote{Conventionally, the primary $\gamma$-ray matrix is denoted by $P$. However, to avoid a notation conflict with the posterior distribution introduced later, we use $F$.}. This matrix, $F(E_\gamma, E_x)$, can be factorized \cite{schiller2000} as
\begin{equation}
F(E_\gamma, E_x) \propto \rho(E_x - E_\gamma)\, \mathcal{T}(E_\gamma),
\end{equation}
where $\rho(E_x - E_\gamma)$ is the NLD at the final excitation energy and $\mathcal{T}(E_\gamma)$ is the $\gamma$-ray transmission coefficient. For dipole transitions, $\mathcal{T}(E_\gamma)$ is related to the $\gamma$SF $f(E_\gamma)$ through $\mathcal{T}(E_\gamma) = 2\pi f(E_\gamma) E_\gamma^3$.
The functions $\rho$ and $\mathcal{T}$ can be determined within the statistical region of the  primary $\gamma$-ray matrix as described in Ref.~\cite{schiller2000}. The extracted  $\gamma$SF and NLD are shown in Fig.\ref{fig:2dmattrix}(b) and Fig.\ref{fig:2dmattrix}(c) respectively.
The experimental details and extraction procedure are described in Ref.~\cite{sebastian100Zr}. 

The principal challenge of the Oslo method is that the experimentally extracted NLD and $\gamma$SF are not uniquely determined. Instead, the method determines only their functional forms, while the absolute scaling and common slope remain unconstrained. Consequently, an infinite family of NLD and $\gamma$SF solutions reproduces the experimental primary $\gamma$-ray matrix through the transformations~\cite{schiller2000}

\begin{equation}
\tilde{\rho}(E_x-E_{\gamma}) =
A\exp\left[\alpha(E_x-E_{\gamma})\right]
\rho(E_x-E_{\gamma}),
\label{transform1}
\end{equation}

\begin{equation}
\tilde{\mathcal{T}}(E_{\gamma}) =
B\exp\left[\alpha E_{\gamma}\right]
\mathcal{T}(E_{\gamma}),
\label{transform2}
\end{equation}

where $A$ and $B$ are scaling parameters and $\alpha$ is the common slope parameter. These three parameters must be constrained using external information. When such information is incomplete or unavailable, as is the case for $^{100}$Zr, the normalization becomes ambiguous and introduces significant systematic uncertainties. Addressing this ambiguity is the primary motivation for the Bayesian framework developed in this work.

For the $\beta$ decay of $^{100}$Y, which has a $1^-$ ground state~\cite{nndc2012}, the assumption of allowed $\beta$ decay followed predominantly by dipole $\gamma$-ray transitions restricts the populated spin range in $^{100}$Zr to $J=0$–$3$ for both parities. The known low-lying discrete levels of $^{100}$Zr from ENSDF~\cite{nndc2012}, subject to this spin-parity restriction, are therefore used to constrain the scaling parameter $A$ for the NLD. The remaining two parameters, $\alpha$ and $B$, are traditionally determined using $D_0$ and $\langle\Gamma_\gamma\rangle$ at the neutron separation energy, neither of which is experimentally available for $^{100}\mathrm{Zr}$. To overcome this limitation, we use the experimentally established $\gamma$SF of $^{97}$Zr~\cite{Sebastian2026_97Zr} and assume that the $\gamma$SF of $^{100}$Zr exhibits similar behavior in the higher-energy region ($E_{\gamma}\gtrsim3$~MeV). This assumption provides the necessary constraints for   $\alpha$ and $B$. However, this procedure introduces systematic uncertainties associated with the determination of the parameters, $\alpha$ and $B$. These are in addition to the statistical uncertainties inherent in the $\beta$-Oslo extraction procedure. To quantify both sources of uncertainty in a statistically rigorous manner, we employ a Bayesian inference framework together with theoretical NLD and $\gamma$SF models implemented in TALYS~2.0~\cite{talys}. Once these uncertainties have been quantified, they can be propagated consistently to derived nuclear quantities, such as neutron-capture cross sections and astrophysical reaction rates. The Bayesian methodology and its implementation for both normalization and uncertainty quantification are described in the following sections.

\section{The Bayesian inference framework}

\begin{figure*}[htb]
  \centering
  \includegraphics[width=0.7\textwidth ]{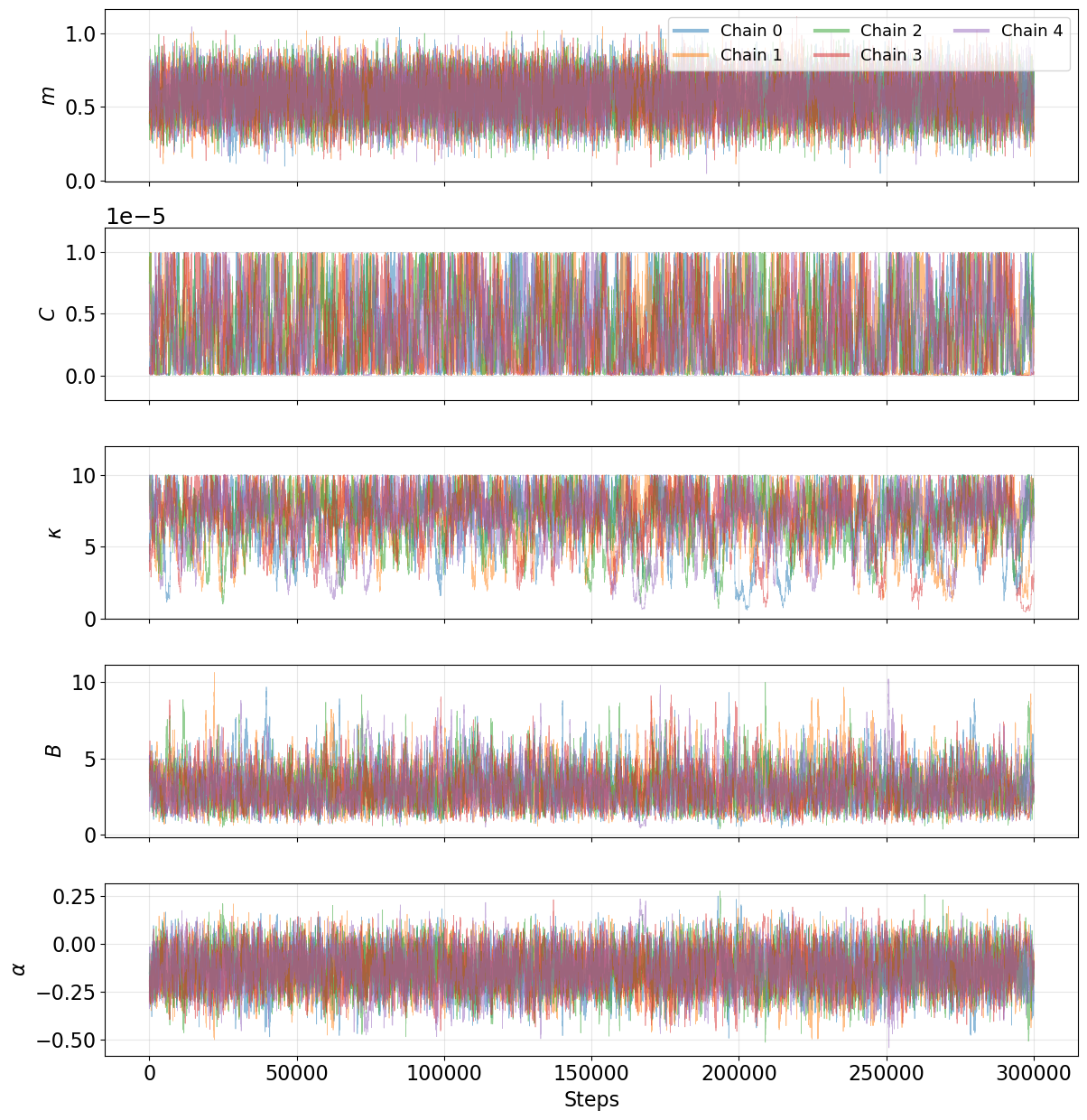}
  \caption{MCMC chains initialized with different initial conditions showing convergence to consistent posterior values for each parameter over 300,000 MCMC steps. The parameters $\kappa$ and $m$ are constrained to the ranges $0 \leq \kappa \leq 10$ and $0.1 \leq m \leq 10$, respectively, consistent with the limits implemented in TALYS 2.0. These imposed bounds account for the apparent truncation of the corresponding parameter traces.}
  \label{fig:chains}
\end{figure*}

In this section, we provide a brief overview of the Bayesian inference framework
employed throughout this work. Bayesian inference~\cite{gelman2013bayesian,phillips2021get}  provides a systematic approach for estimating unknown model parameters while simultaneously quantifying their associated uncertainties. 

We consider a model described by a set of unknown parameters,

\begin{equation}
\boldsymbol{\theta}=(\theta_1,\theta_2,\ldots,\theta_M),
\end{equation}

and a set of experimental observations,

\begin{equation}
\mathbf{y}=(y_1,y_2,\ldots,y_N),
\end{equation}

with corresponding experimental uncertainties,

\begin{equation}
\boldsymbol{\sigma}=(\sigma_1,\sigma_2,\ldots,\sigma_N).
\end{equation}

Within the Bayesian framework, the relationship between the experimental observations and the unknown model parameters is described probabilistically. The likelihood function, $P(\mathbf{y}\mid\boldsymbol{\theta})$, relates to the probability of observing the given data for a particular fixed set of model parameters. Prior probability distributions, $\pi(\boldsymbol{\theta})$, incorporate existing knowledge, physical constraints, or assumptions about the unknown parameters. The combination of the likelihood and prior distributions gives the posterior probability distribution, which represents the updated knowledge of the model parameters after incorporating the experimental data. Bayes' theorem defines this relationship as~\cite{gelman2013bayesian}

\begin{equation}
P(\boldsymbol{\theta}\mid\mathbf{y})
\propto
P(\mathbf{y}\mid\boldsymbol{\theta})\,
\pi(\boldsymbol{\theta}),
\label{eq: posterior}
\end{equation}
where $P(\boldsymbol{\theta}\mid\mathbf{y})$ is the posterior probability distribution of the parameters given the experimental data.

Assuming that the experimental uncertainties are independent and normally distributed, and that the underlying physical model is capable of describing the data well, the likelihood function can be expressed as

\begin{equation}
P(\mathbf{y}\mid\boldsymbol{\theta})
\propto
\exp\left[-\frac{\chi^2(\boldsymbol{\theta})}{2}\right],
\end{equation}
where the chi-square function is given by the usual weighted sum of the squared residuals,

\begin{equation}
\chi^2(\boldsymbol{\theta})
=
\sum_{i=1}^{N}
\left(
\frac{y_i-f_m(x_i;\boldsymbol{\theta})}
{\sigma_i}
\right)^2.
\end{equation}
Here, $f_m(x_i;\boldsymbol{\theta})$ represents the model prediction corresponding to the experimental observation $y_i$. In the case where the associated experimental uncertainties $\sigma_i$ are not fully known, or if we suspect the underlying model $f_m(x_i,\boldsymbol{\theta)}$ might have strong systematic deviations from the data, the Bayesian framework can be extended to estimate the unknown uncertainties together with the model parameters~\cite{gelman2013bayesian}.

The posterior probability distribution in $\boldsymbol{\theta}$ is sampled using the Metropolis-Hasting MCMC algorithm~\cite{gilks1995markov,hastings1970monte}. This algorithm uses various ``walkers" that explore the parameter space by accepting or rejecting proposed steps, and the obtained samples follow the underlying probability distribution. These resulting samples provide a statistical representation of the parts of the parameter space consistent with the data, and can be used to infer parameter uncertainties and correlations. 
In the following sections, this Bayesian framework is applied to the normalization and uncertainty quantification of the NLD and $\gamma$SF.


\section{Constraining the $\gamma$SF within the Bayesian framework}

\begin{figure*}[htb]
  \centering
  \includegraphics[width=0.7\textwidth ,height=11 cm]{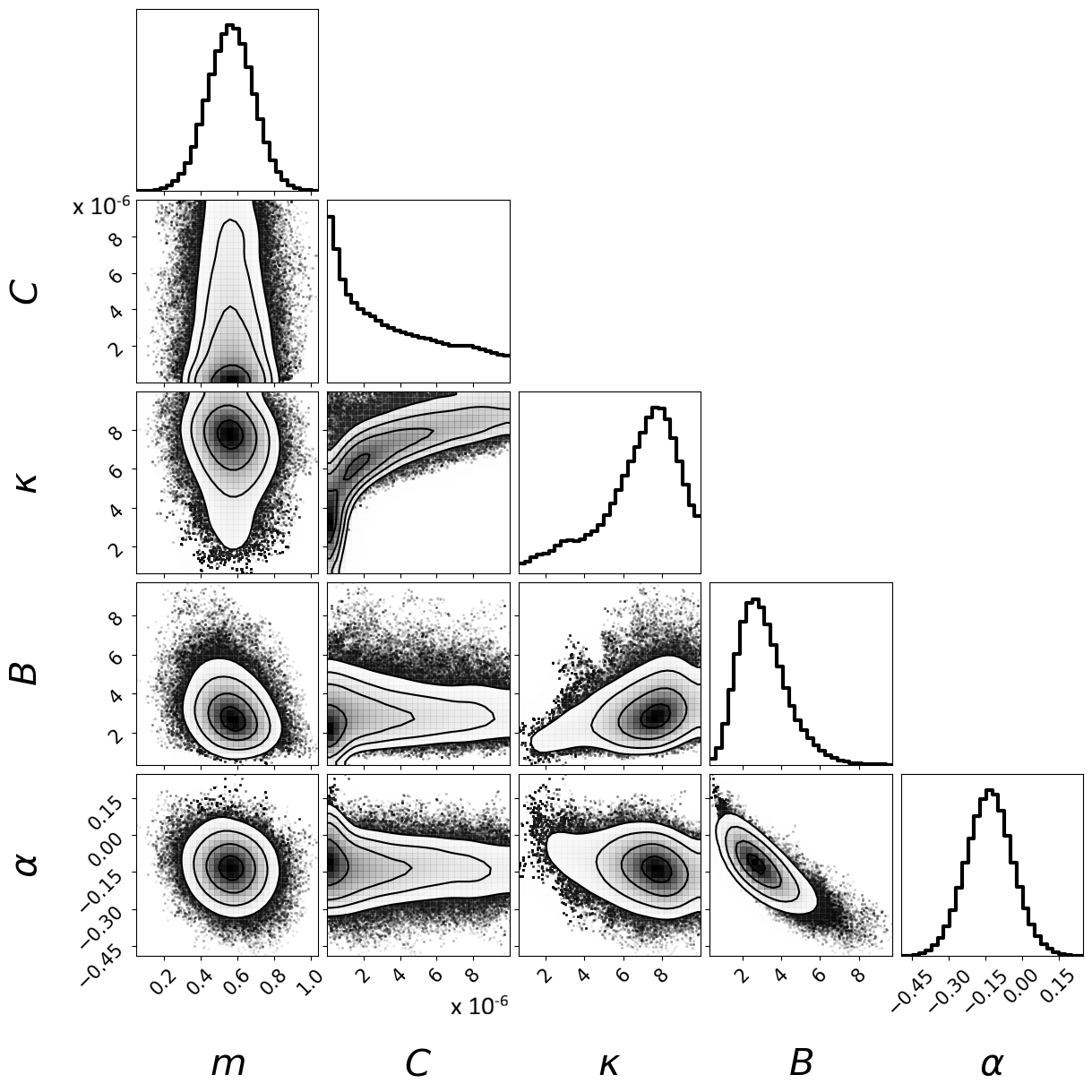}
  \caption{ Corner plot of the five-dimensional posterior distribution obtained from MCMC sampling. The diagonal panels show the marginalized posterior distributions of $C$, $\kappa$, $m$, $\alpha$, and $B$, while the off-diagonal panels show their pairwise correlations.}
  \label{fig:corner_plot}
\end{figure*}

\begin{figure}[htb]
  \centering
  \includegraphics[width=0.47\textwidth,height =5.5 cm]{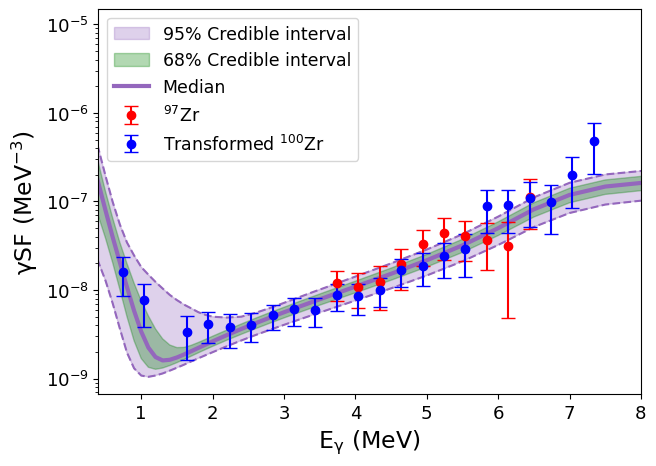}
  \caption{The blue points with error bars correspond to the geometric-median-transformed $\gamma$SF of $^{100}$Zr while the red points are the experimental $\gamma$SF data for $^{97}$Zr. Also shown are the 95\% and 68\% credible interval of the model predictions with median value in purple solid line. Further details are provided in the text. }
  \label{fig:bayesian_gsf}
\end{figure}

We have two experimental datasets that can be used to constrain the $\gamma$SF model in TALYS 2.0. The first
is the $\gamma$SF of $^{100}\mathrm{Zr}$ extracted using the $\beta$-Oslo method,
for which the absolute scaling and slope remain undetermined (cyan points in Fig.\ref{fig:2dmattrix}(b)). The second is the experimentally established $\gamma$SF of $^{97}$Zr at higher $\gamma$-ray energies (red points in Fig.\ref{fig:2dmattrix}(b)), which is assumed to exhibit the same energy dependence as the $\gamma$SF of $^{100}$Zr in this energy region. This second dataset  provides the information required to constrain the parameters $\alpha$ and $B$.

As briefly mentioned in Sec.~2, we use theoretical $\gamma$SF models implemented in TALYS~2.0 with the Bayesian inference framework to perform both the normalization and uncertainty quantification. We first select an appropriate $\gamma$SF model for the $^{100}\mathrm{Zr}$ data in TALYS~2.0. In the present work, we adopt \texttt{strength = 3}~\cite{Goriely2002} for the E1 component and \texttt{strengthM1 = 1}~\cite{talys} for the M1 component of the $\gamma$SF, as these models provide a reasonable description of the experimental $\gamma$SF and therefore serve as suitable starting points for the analysis.

Three free parameters are used to describe the theoretical $\gamma$SF model. Two parameters, $C$ and $\kappa$, govern the low-energy M1 upbend $u(E_{\gamma})$ observed below 3~MeV, which is parameterized as

\begin{equation}
u(E_{\gamma}) = C\exp\left[-\kappa E_{\gamma}\right].
\end{equation}

The third parameter, $m$, acts as an overall scaling factor for the E1 component.
Together, these parameters define the TALYS $\gamma$SF model, which we denote as
\begin{equation}
    f^{100}_{\mathrm{TALYS}}(E_\gamma; C,\kappa,m) = u(E_{\gamma})+f_{M1}+mf_{E1}
\end{equation}
where $f_{M1}$ is the \texttt{strengthM1 = 1} model and $f_{E1}$ is the \texttt{strength = 3} model for the M1 and E1 components respectively.

Our objective is therefore to determine the probability distribution of the theoretical
parameters $(C,\kappa,m)$ that reproduce the experimental $\gamma$SF of
$^{97}\mathrm{Zr}$ at higher energies, while simultaneously determining the
transformation parameters $(\alpha,B)$ such that the transformed $\gamma$SF model (using Eq.~\eqref{transform2}) reproduces
the experimental $\gamma$SF of $^{100}\mathrm{Zr}$. The complete parameter vector
considered in this section is therefore
$\boldsymbol{\theta} \equiv [C,\kappa,m,\alpha,B]$
corresponding to a five-dimensional parameter space.

For a given parameter vector $\boldsymbol{\theta}$, the agreement between the model
predictions and the experimental data is quantified through a combined chi-square
function,
\begin{equation}
    \chi^2(\boldsymbol{\theta})
    =
    \chi^2_{^{97}\mathrm{Zr}}(\boldsymbol{\theta})
    +
    \chi^2_{^{100}\mathrm{Zr}}(\boldsymbol{\theta})
    \label{chi2}
\end{equation}
The contribution from the $^{97}\mathrm{Zr}$ $\gamma$SF data is given by
\begin{equation}
    \chi^2_{^{97}\mathrm{Zr}}(\boldsymbol{\theta})
    =
    \sum_{i=1}^{N_{97}}
    \left(
    \frac{
    f^{97}_{\mathrm{exp}}(E_{\gamma,i})
    -
    f^{100}_{\mathrm{TALYS}}(E_{\gamma,i};C,\kappa,m)
    }{
    \sigma_{97,i}
    }
    \right)^2
\end{equation}
Here, $f^{97}_{\mathrm{exp}}$ represents the experimental $\gamma$SF of
$^{97}\mathrm{Zr}$ and $\sigma_{97,i}$ denotes the corresponding uncertainty.

The contribution from the $^{100}\mathrm{Zr}$ $\gamma$SF data is given by
\begin{equation}
    \chi^2_{^{100}\mathrm{Zr}}(\boldsymbol{\theta})
    =
    \sum_{i=1}^{N_{100}}
    \left(
    \frac{
    f^{100}_{\mathrm{exp}}(E_{\gamma,i})
    -
    g(E_{\gamma,i};C,\kappa,m,\alpha,B)
    }{
    \sigma_{100,i}
    }
    \right)^2,
\end{equation}
where $f^{100}_{\mathrm{exp}}$ represents the experimental $\beta$-Oslo $\gamma$SF
of $^{100}\mathrm{Zr}$ and and $\sigma_{100,i}$ denotes the corresponding uncertainty. $g$ is the transformed $\gamma$SF model given by:
\begin{equation}
    g(E_\gamma;C,\kappa,m,\alpha,B)
    =
    B\exp\left[\alpha E_\gamma\right]
    f^{100}_{\mathrm{TALYS}}(E_\gamma;C,\kappa,m).
\end{equation}

The parameters $\boldsymbol{\theta}$ are sampled using the MCMC algorithm from the posterior Eq.~\eqref{eq: posterior}. The likelihood term includes the combined $\chi^2$ function Eq.~\eqref{chi2}
with both the experimental $\gamma$SF data of $^{100}$Zr and $^{97}$Zr.
For the parameters $C$, $\kappa$, $m$, and $B$, little prior information is available regarding their true values. We therefore adopt weakly informative Gaussian priors with zero mean and sufficiently large standard deviations to ensure that they have a negligible influence on the posterior distribution. In addition, the physically allowed parameter ranges recommended in TALYS~2.0 are imposed as hard bounds on the parameter space. 

The treatment of the parameter $\alpha$ is different because prior information can be obtained from the NLD. Since $\alpha$ is the common slope parameter connecting the NLD and the $\gamma$SF, constraints on its value can be inferred from the experimentally determined NLD values at low excitation energies. For $^{100}$Zr, the RIPL-3~\cite{ripl3} database provides a complete low-lying level scheme up to 1.19~MeV. There are four experimental NLD points available from the $\beta$-Oslo analysis at excitation energies of 0.141, 0.441, 0.741, and 1.041~MeV. Since TALYS calculations are defined only above 0.25~MeV, the point at 0.141~MeV is excluded, leaving three NLD points for the determination of $\alpha$. These low-energy NLD values are constrained by the known discrete levels and therefore represent absolute measurements rather than values with an arbitrary slope. Using the NLD transformation given in Eq.~\eqref{transform1}, these absolute NLD values and their corresponding uncertainties are used to infer the value of $\alpha$ and its uncertainty for each of the three data points. These individual constraints are then combined to obtain a mean value and standard deviation of $\alpha$, used in the construction of the Gaussian prior distribution $\pi(\alpha)$.

Having specified the likelihood and prior distributions, the posterior probability can be evaluated for a given parameter vector $\boldsymbol{\theta}$ to allow the use of the
MCMC algorithm. The convergence of each parameter is verified using multiple MCMC chains with different initial conditions, as illustrated in Fig.~\ref{fig:chains}. The corresponding marginalized posterior distributions and pairwise parameter correlations are presented in the corner plot shown in Fig.~\ref{fig:corner_plot}. The sampled values of the TALYS model parameters $(C,\kappa,m)$ are then used to evaluate 
$f_{\mathrm{TALYS}}^{100}(E_\gamma;C,\kappa,m)$. At each $E_\gamma$, the ensemble of predictions obtained from the posterior samples is used to determine the median $\gamma$SF prediction and the corresponding $95\%$ and $68\%$ pointwise credible intervals, as shown in Fig.~\ref{fig:bayesian_gsf}.  The figure also displays the experimental $\gamma$SF of $^{100}$Zr, transformed using one representative set of transformation parameters $(\alpha, B)$ corresponding to the geometric median of the five-dimensional posterior samples (blue points).

\section{Constraining NLD through the Bayesian framework}

We  start with an NLD model in TALYS~2.0 for $^{100}$Zr experimental data. We choose \texttt{ldmodel = 5}~\cite{Goriely2008}, as it is the recommended model in RIPL-3~\cite{ripl3}. Its functional form is given by

\begin{equation}
\rho^{100}_{\mathrm{TALYS}}(E_x;c,\delta)
=
\exp\left[c\sqrt{E_x-\delta}\right]
\rho_5(E_x-\delta),
\end{equation}

where $\rho_5$ is the NLD predicted by \texttt{ldmodel = 5}, while $\boldsymbol{\theta}=[c,\delta]$ are its tunable parameters. Note that this model has been refined to include only the spin range populated in the experiment so that it can be directly compared with the experimental NLD.

From the previous section, we have the MCMC-sampled posterior distribution of the parameter set $\{(C,\kappa,m,\alpha,B)\}$. Since $\alpha$ is one of the parameters that transforms the optimal $\gamma$SF model $f_{\mathrm{TALYS}}^{100}(E_\gamma;C,\kappa,m)$ to  $g(E_\gamma;C,\kappa,m,\alpha,B)$, it must also be used to perform the corresponding inverse transformation on the experimental NLD using Eq.~\eqref{transform1} in order to apply the required slope correction. To reduce the computational cost, we downsample the MCMC posterior samples of $\alpha$ to a set ${\alpha_p}$ containing approximately 300\footnote{The choice of 300 is empirical; increasing this number leads to only negligible changes in the results.} values.

\begin{figure}[htb]
  \centering
  \includegraphics[width=0.47\textwidth
  ]{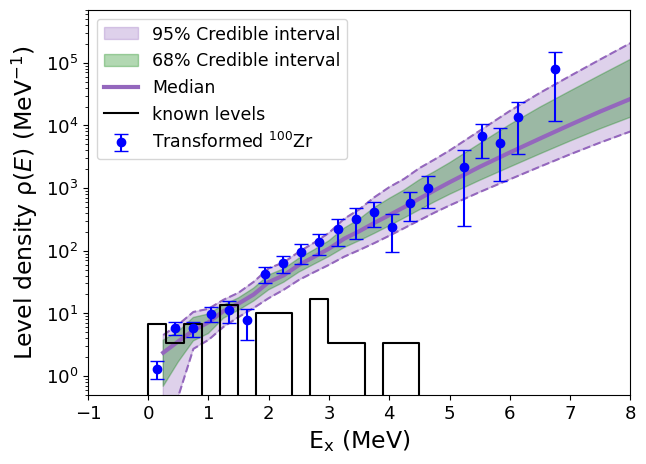}
  \caption{The blue points with error bars correspond to the median-transformed NLD of $^{100}$Zr. Also shown are the 95\% and 68\% credible interval of the model predictions with median value in purple solid line. Further details are provided in the text. }
  \label{fig:bayesian_nld}
\end{figure}

\begin{figure*}[t]
  \centering
  \begin{minipage}[t]{0.48\textwidth}
    \centering
    \includegraphics[width=\textwidth, height = 5cm]{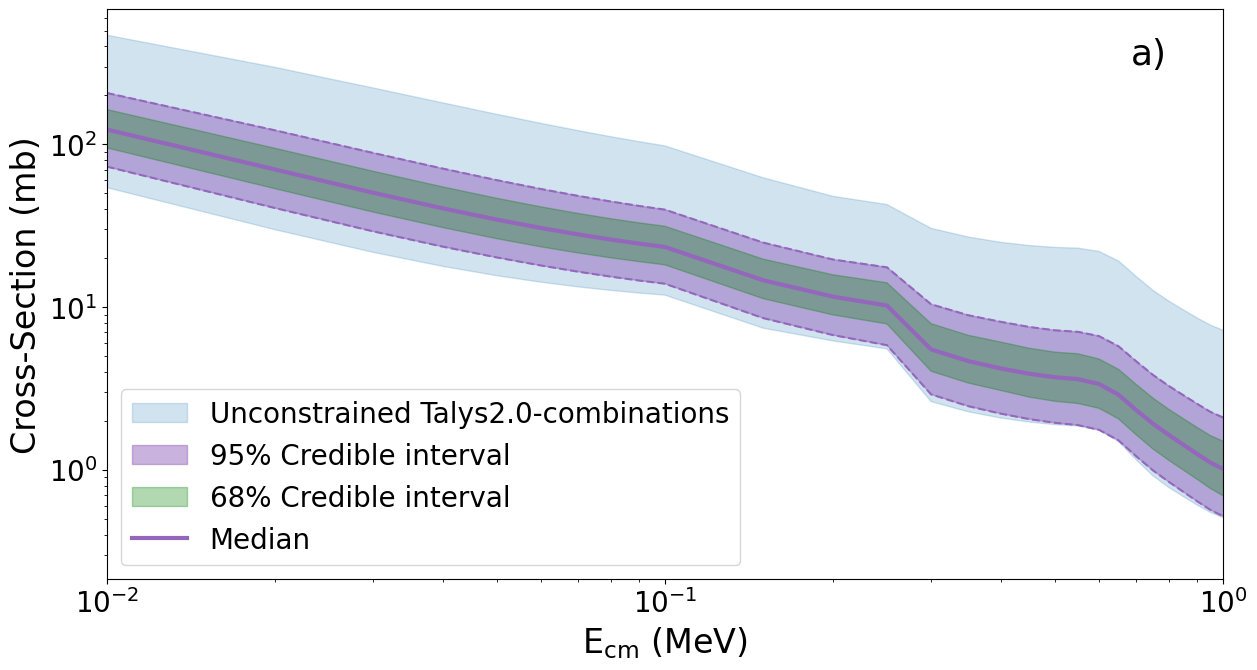}
  \end{minipage}%
  \hspace{-0.5 em}
  \begin{minipage}[t]{0.48\textwidth}
    \centering
    \includegraphics[width=\textwidth, height = 5cm]{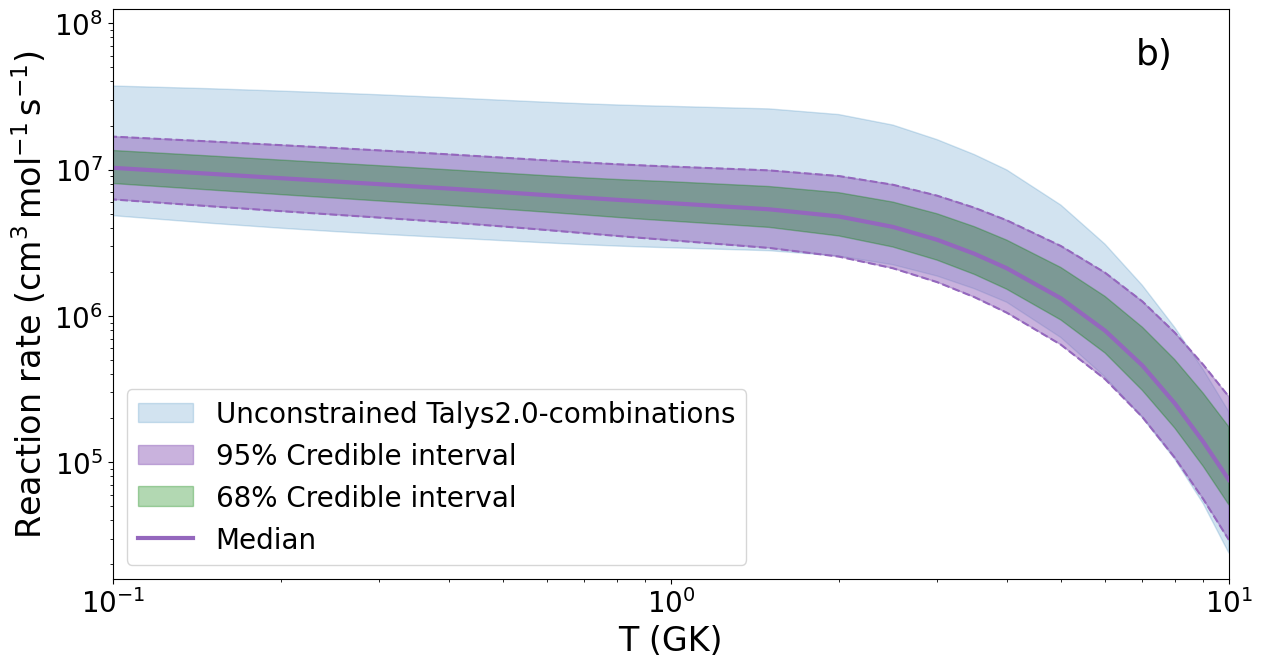}
  \end{minipage}
  \caption{ $^{99}$Zr$(n,\gamma)^{100}$Zr cross-section (a) and reaction rate (b). The purple band corresponds to 95\% credible interval with the median shown as the thick purple line. Green band is the 68\% credible interval. The light blue band represents the default model combinations in TALYS2.0  }
  \label{fig:cs_rr}
\end{figure*}

For each $\alpha \in \{\alpha_p\}$, we calculate the likelihood $P(\mathbf{y}|\boldsymbol{\theta})$, where $\mathbf{y}$ now corresponds to the inverse-transformed experimental NLD. The corresponding chi-square function is given by

\begin{equation}
\chi^2_{^{100}\mathrm{Zr}}(\boldsymbol{\theta})
=
\sum_{i=1}^{N_{100}}
\left(
\frac{
\rho_{\mathrm{exp}}^{100,\alpha}(E_{x,i})
-
\rho^{100}_{\mathrm{TALYS}}(E_{x,i};c,\delta)
}
{\sigma_{100,i}^{\alpha}}
\right)^2,
\end{equation}
where $\rho_{\mathrm{exp}}^{100,\alpha}(E_{x,i})$ denotes the experimental NLD of $^{100}$Zr after applying the inverse transformation using a value $\alpha\in\{\alpha_p\}$, while $\sigma_{100,i}^{\alpha}$ represents the corresponding inverse-transformed uncertainty. As in the previous section, weakly informative Gaussian priors are assigned to each model parameter. Having specified the likelihood and prior distributions,
the posterior probability $P(\boldsymbol{\theta}\mid\mathbf{y})$ can be
evaluated for a given parameter vector  $\boldsymbol{\theta}$.  MCMC sampling is then performed for each value of $\alpha\in{\alpha_p}$, generating 300,000 samples in the $(c,\delta)$ parameter space. To reduce the computational cost, these samples are downsampled to 300 posterior samples for each $\alpha\in{\alpha_p}$. The convergence of the sampled parameters is verified following the same procedure used in the previous section.

Finally, the posterior samples obtained for the different values of $\alpha$ are combined to construct a global ensemble of \texttt{ldmodel = 5} curves that incorporates both the statistical uncertainty of the experimental NLD and the systematic uncertainty associated with the slope parameter $\alpha$. This ensemble is then used to construct the median NLD prediction together with the corresponding 95\% and  68\% credible interval, as shown in Fig.~\ref{fig:bayesian_nld}. The figure also displays the experimental  NLD of $^{100}$Zr, tranformed using one representative value of $\alpha$ corresponding to the median of the set $\{\alpha_p\}$ .

\section{Cross-section and Reaction-rate of $^{99}$Zr$(n,\gamma)^{100}$Zr}

The calculation of the cross section and reaction rate is straightforward once
the posterior samples obtained in the previous sections are available.
From Section~4, we have the posterior samples
\[
p_{{\gamma}SF}=\{(C,\kappa,m,\alpha,B)\},
\]
while from Section~5, we have the posterior samples
\[
p_{NLD}^{\alpha}=\{(c,\delta)\}
\]
for each $\alpha\in\{\alpha_p\}$. Since $\alpha$ is the common parameter
connecting these two posterior samples, we combine them by associating
the posterior samples of $(c,\delta)$ corresponding to a given value of
$\alpha$ with the posterior samples of $(C,\kappa,m)$ obtained for the same
value of $\alpha$. This results in a combined posterior ensemble
\[
p_f=\{(C,\kappa,m,c,\delta)\},
\]
containing the complete set of TALYS~2.0 model parameters where
$(C,\kappa,m)$ define the $\gamma$SF model, while $(c,\delta)$ define the NLD
model.

This combined posterior ensemble $p_f$ is then used as input to the TALYS~2.0
reaction code, where each parameter set is used to calculate the corresponding
neutron-capture cross section and astrophysical reaction-rate for $^{99}$Zr$(n,\gamma)^{100}$Zr. These calculations are then used to construct the median predictions together with the corresponding $95\%$ and 68\% credible intervals. Figs.\ref{fig:cs_rr}(a) and (b) shows this for cross section and reaction rate respectively. For comparison, predictions obtained using the default\footnote{Here, “default” refers to calculations performed using the models implemented in TALYS 2.0 without explicitly modifying their parameters, thereby retaining the built-in parameter values for the nucleus of interest.} TALYS 2.0 model combinations are also shown. These combinations include 9 default strength models, with and without the upbend, combined with 6 default ldmodels, resulting in the light-blue band. The comparison demonstrates the reduction in uncertainty achieved using the present Bayesian framework.

\section{Summary and Conclusions}

In this work, we have presented a Bayesian framework for quantifying uncertainties in NLD and $\gamma$SF extracted using the Oslo method. The framework combines TALYS~2.0 nuclear models with a MCMC algorithm to infer posterior distributions for the model and transformation parameters governing the normalization. This provides a consistent treatment of the statistical uncertainties associated with the Oslo method and the systematic uncertainties arising from the transformation procedure.

The methodology was demonstrated using the $\beta$-Oslo analysis of $^{100}$Zr populated through the $\beta$ decay of $^{100}$Y. The extracted quantities from $\beta$-Oslo were used to constrain the parameters of the NLD and $\gamma$SF models implemented in TALYS 2.0 within a Bayesian framework. The resulting posterior distributions were propagated through TALYS~2.0 to quantify the uncertainties in the $^{99}$Zr$(n,\gamma)^{100}$Zr cross section and astrophysical reaction rate.

Although demonstrated for $^{100}$Zr, the framework is generally applicable to Oslo-method analyses where incomplete normalization information introduces significant systematic uncertainties. By providing a statistically consistent treatment of normalization and model uncertainties and their propagation to reaction observables, the present approach provides a practical methodology for improving the reliability of nuclear data for reaction modeling and nuclear astrophysics.

\section*{Acknowledgements}
We thank the staff at Argonne National Laboratory (ANL) for their assistance and support during the preparation and execution of the experiment. This research used resources of ANL's ATLAS facility, which is a DOE Office of Science User Facility. This material is based upon work supported by the U.S. Department of Energy, Office of Science, Office of Nuclear Physics, under Contract No. DE-AC02-06CH11357. This work was performed in part under the auspices of the U.S. Department of Energy by Lawrence Livermore National Laboratory under Contract No. DE-AC52-07NA27344. We also acknowledge support from the U.S. National Science Foundation under Grant Nos. PHY-1848177 (CAREER), PHY-2310059, PHY-2209429, PHY-119425, and DGE-2236418.




\bibliographystyle{elsarticle-num} 
\bibliography{example}






\end{document}